# AI-Guided Discovery of Magnetism in a Trinuclear $Fe_2Ni$ Metal–Organic Framework

Thilini M. Dinamithra,[1] Avinash Pathapati,[2,5] Raman Mishra,[3] J. N. Hohman,[1] Menka Jain,[3,4] and Alexander V. Balatsky[2,5*]

*[1] Department of Chemistry, University of Connecticut, Storrs, CT 06269, USA*
*[2] Doublet Labs, USA*
*[3] Department of Physics, University of Connecticut, Storrs, CT 06269, USA*
*[4] Institute of Materials Science (IMS), University of Connecticut, Storrs, CT 06269, USA*
*[5] Nordita, Stockholm University and KTH Royal Institute of Technology, Hannes Alfvéns väg 12, SE-106 91 Stockholm, Sweden*
**Corresponding author: balatsky@hotmail.com*

## Abstract

We report the synthesis and magnetic characterization of a mixed-metal $Fe_2Ni$ terephthalate metal–organic framework (MOF), $Fe_2NiH_{12}(C_8O_5)_3$, that was proposed by the Doublet Labs AI materials-discovery platform as a magnetic candidate and selected by the Hohman group for experimental testing. The compound was prepared solvothermally from Fe(III) and Ni(II) salts and terephthalic acid in DMF, with and without HCl modulation. No magnetic data have previously been reported for this framework, and the measurements presented here are the first characterization of its magnetism. Magnetometry (1.8–400 K, $\leq 5$ T), corrected for a separately measured empty-holder background, shows a strongly reduced paramagnetic moment and no long-range order or intrinsic hysteresis above 1.8 K. A joint fit of the susceptibility and of magnetization isotherms at 1.8, 2 and 10 K with an exact 108-state model of isolated $Fe(III)_2Ni(II)(\mu_3\text{-}O)$ trimers gives antiferromagnetic $J_1(Fe–Ni) = -143 \pm 15$ K and $J_2(Fe–Fe) = -72 \pm 8$ K. The ratio $J_2/J_1 = 0.503$ places each cluster at a spin-frustration crossover: the ground state is a spin singlet with a triplet only $\Delta \approx 1.5$ K above it, instead of the $S = 4$ ferrimagnetic state expected from collinear moment counting. Symmetry-allowed Dzyaloshinskii–Moriya exchange, which would mix the singlet and triplet, does not improve the description and is bounded to $|D| < 0.12$ K. Following the classification of MOF magnets by Thorarinsdottir and Harris, we discuss why this framework is a gapped cluster paramagnet rather than an ordered magnet, predict a field-induced singlet–triplet crossing near 1.1 T, and identify near-degenerate, field-switchable trimer states as a new target for AI-guided screening.

## 1. Introduction

Metal–organic frameworks (MOFs) are crystalline networks of metal ions or clusters joined by organic linkers.[1–4] Their modular, reticular chemistry gives control over pore size, topology and metal environment that is unmatched by inorganic solids, and the 2025 Nobel Prize in Chemistry recognized S. Kitagawa, R. Robson and O. M. Yaghi for their development.[5] More than $10^5$ MOF structures are now known.

Magnetic MOFs add a spin degree of freedom to this design space.[6,7] Paramagnetic metal nodes coupled through short bridges (oxo, hydroxo, carboxylate, azolate, cyanide) give molecule-based magnets with tunable exchange, anisotropy and dimensionality. As reviewed by Thorarinsdottir and Harris,[7] the central difficulty is that organic linkers usually transmit only weak exchange, so most MOF magnets order below ~20 K. The exceptions use short inorganic bridges, extended M–O–M chains, or radical linkers; ordering above room temperature has been reached in reduced metal–organic magnets.[8] Magnetic MOFs are also studied for spintronics, sensing and switchable devices,[9] and Fe(III) carboxylate MOFs are used as MRI-active nanocarriers.[10,11]

The magnetic MOF space is too large to explore by trial synthesis. Curated computational sets such as QMOF[12] and universal machine-learning interatomic potentials with magnetic-moment outputs, such as CHGNet,[13] now allow relaxation and spin estimates for very large numbers of hypothetical frameworks. Doublet Labs has used these tools to build the $M^2OF$ database of candidate magnetic MOFs.[14]

Here we report the first experimental test of a compound proposed by this platform. From a short list of AI-proposed Fe/Ni frameworks, the Hohman group selected $Fe_2NiH_{12}(C_8O_5)_3$ for synthesis because it uses an inexpensive, widely available linker (terephthalic acid) and a standard solvothermal route. No magnetic measurements have been reported for this composition or for the related $Fe_2Ni$-MIL-88B phase, so the data presented here are the first set of magnetic results on this framework, and no earlier magnetic data are available for comparison. We describe its synthesis (Section 2), its structure and relation to the known $Fe_2Ni$-MIL-88B phase (Section 3), magnetometry (Section 4), an exact exchange model including antisymmetric exchange (Section 5), and a discussion of its magnetism in the framework of the MOF-magnet literature (Section 6).

## 2. Experimental Procedure: Synthesis

**Materials.** Iron(III) nitrate nonahydrate ($Fe(NO_3)_3 \cdot 9H_2O$, 98%), nickel(II) chloride hexahydrate ($NiCl_2 \cdot 6H_2O$, 98%), terephthalic acid ($C_8H_6O_4$, $H_2BDC$, 98%), N,N-dimethylformamide (DMF, anhydrous, 99.8%), hydrochloric acid (HCl, 37 wt%), absolute ethanol (99.8%) and acetone (99.5%) were purchased from Sigma-Aldrich and used as received without further purification.

**Synthesis of $Fe_2NiH_{12}(C_8O_5)_3$ (without HCl).** In a typical synthesis, $Fe(NO_3)_3 \cdot 9H_2O$ (0.667 mmol, 269.3 mg) and $NiCl_2 \cdot 6H_2O$ (0.333 mmol, 79.2 mg) were dissolved in 10 mL of DMF under stirring for 10 min, maintaining the Fe:Ni molar ratio of 2:1. Separately, terephthalic acid (1.0 mmol, 166.1 mg) was dissolved in 5 mL of DMF with sonication and added gradually to the metal-salt solution under continuous stirring. After stirring for 30 min, the mixture was transferred into a 25 mL Teflon liner, sealed in a stainless-steel autoclave and heated at 160 °C for 24 h or 72 h. After cooling to room temperature, the solid was collected by centrifugation, washed three times with DMF (10 mL each) to remove unreacted $H_2BDC$ and three times with ethanol (10 mL each), and dried at 60 °C overnight (yield ≈ 100 mg).

**Synthesis in the presence of HCl.** HCl-modulated samples were prepared by the same procedure except for the acid addition. After the metal salts and $H_2BDC$ were mixed in DMF (15 mL total), concentrated HCl (37 wt%, ~12 M; 83 µL, 1.0 molar equivalent relative to total metal) was added dropwise under stirring, giving a final HCl concentration of ~0.066 M. A control sample without HCl was prepared under identical conditions. The mixtures were stirred for a further 10 min, sealed in 25 mL Teflon-lined autoclaves and heated at 160 °C for 24 h or 72 h. Products were collected, washed and dried as above.

**Powder X-ray diffraction.** PXRD patterns of the products obtained at 160 °C for 24 h and 72 h, without and with HCl (1.0 equiv. per metal), are given in the Supporting Information (Section S1, Figures S1 and S2). A 3.5 mg portion of the polycrystalline product was used for the magnetometry reported here.

## 3. AI-Proposed Structure and Trinuclear Building Unit

**Proposed compound.** The candidate, $Fe_2NiH_{12}(C_8O_5)_3$ ($C_{24}H_{12}Fe_2NiO_{15}$, M = 710.73 g $mol^{-1}$), was proposed by the Doublet Labs platform[14] on a vanadium terephthalate parent framework, with Fe and Ni assigned to distinct metal sites and the structure relaxed by a fine-tuned CHGNet potential. The relaxed cell is triclinic, P1, Z = 2, with a = 6.827 Å, b = 21.215 Å, c = 21.190 Å, α = 119.64°, β = 89.99° and γ ≈ 90° (Figure 1). The metric is pseudo-hexagonal (b ≈ c, α ≈ 120°): one-dimensional hexagonal channels run along a and are walled by terephthalate ($BDC^{2-}$) linkers that join $MO_6$ octahedra. The formula corresponds to $M_3(\mu_3\text{-}O)(BDC)_3(OH_2)_2$ with aqua hydrogens omitted; with 2 Fe(III) + Ni(II) = +8 and $\mu_3\text{-}O^{2-}$ + 3 $BDC^{2-}$ = −8, the framework is charge-neutral. The model predicts large local moments on both metals (3.4–3.9 $\mu_B$ per Fe, ~1.3 $\mu_B$ per Ni), i.e. high-spin ions with covalency-reduced moments.

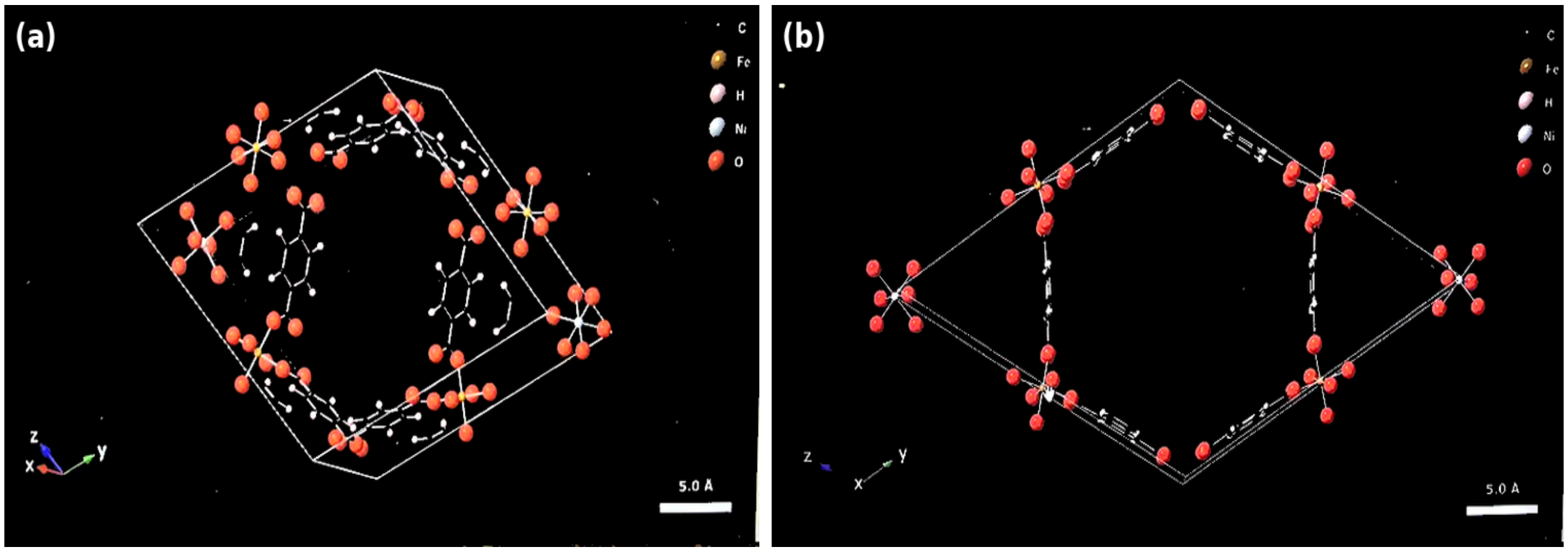

**Figure 1.** AI-proposed structure of $Fe_2NiH_{12}(C_8O_5)_3$ rendered in CrystalMaker (P1, a = 6.827, b = 21.215, c = 21.190 Å, α = 119.64°). (a) Oblique view of the unit cell showing $MO_6$ octahedra and BDC linkers. (b) View along a showing the hexagonal channel walled by terephthalate. Fe gold, Ni grey-white, O red, C and H white; scale bars 5 Å.

**Relation to prior literature.** The composition and metal-cluster chemistry coincide with $Fe_2Ni$-MIL-88B, reported by Vuong, Pham and Do in 2013 for porosity[15] and later studied as an oxygen-evolution electrocatalyst.[16] Neither study reported magnetic properties. MIL-88B is a flexible acs-net framework built from $M_3(\mu_3\text{-}O)(O_2C\text{–})_6L_3$ trimers joined by BDC.[17] Whether the as-made powder adopts the predicted packing or the MIL-88B net is to be settled by Rietveld comparison of the measured pattern with both simulated patterns. Both structures contain the same $Fe_2Ni(\mu_3\text{-}O)$ trinuclear unit, which controls the magnetism analyzed below.

We emphasize two aspects of the present work:

i) The stability of the candidate $Fe_2NiH_{12}(C_8O_5)_3$ was predicted in silico by AI[14] without prior knowledge of refs 15 and 16. The observed stability of $Fe_2NiH_{12}(C_8O_5)_3$ is therefore a validation of the method.[14]

ii) The magnetic character of this MOF was also predicted in ref 14 and had not been addressed in the prior literature. To our knowledge, this work is the first probe of its magnetism, and the magnetic analysis is based on an AI-generated material.

**Trinuclear building unit.** Three octahedral metals surround a central $\mu_3$-oxide; each metal pair is also bridged by two syn,syn carboxylates, and a terminal ligand L ($H_2O$, DMF or an anion) sits trans to the $\mu_3$-O. The M···M separation is ~3.3 Å.[18] For $Fe(III)_2Ni(II)$ the unit is an isosceles triangle with two Fe–Ni edges (exchange $J_1$) and one Fe–Fe edge ($J_2$) (Figure 2). The triangle has no inversion center, so antisymmetric (Dzyaloshinskii–Moriya) exchange is symmetry-allowed on every edge; the mirror plane through Ni perpendicular to the Fe–Fe edge relates the two Fe–Ni bonds. Adjacent trimers are linked only through BDC, with metal–metal separations of ~10 Å.

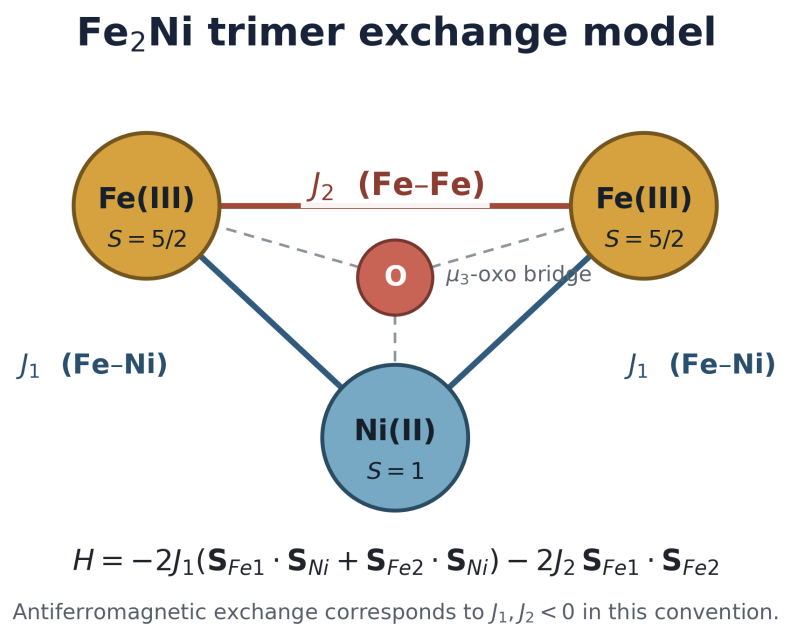

**Figure 2.** Isosceles $Fe(III)_2Ni(II)(\mu_3\text{-}O)$ trimer. Two Fe–Ni edges couple through $J_1$ and the Fe–Fe edge through $J_2$; $J < 0$ is antiferromagnetic.

## 4. Magnetic Characterization

Because no magnetic measurements on this framework have been reported, the data below are the first magnetic results for this compound and are analyzed on their own. Temperature- and dc-field-dependent magnetization of the sample was measured with the vibrating sample magnetometer (VSM) option of a DynaCool system (Quantum Design Inc.) (Section 7). The empty sample holder was measured separately under the same conditions (M(T) at 500 Oe; M(H) to ±5 T at 1.8 and 2 K) and subtracted from all data (Supporting Information, Section S3). Molar quantities in this section are nominal, calculated with $M_w = 710.7$ g $mol^{-1}$ per $Fe_2Ni$ and $m = 3.5$ mg:

$$\chi_{mol} = \frac{M}{H} \frac{M_w}{m}, \qquad \mu_{eff} = \sqrt{8\,\chi_{mol} T}\ \mu_B \qquad (1)$$

with M in emu, H in Oe and $\chi_{mol}$ in $cm^3$ $mol^{-1}$. The joint fit of Section 5 shows that the measured moment is larger than this nominal normalization implies by a common factor of $1/n = 1.38$; this is discussed in Sections 5 and 6.5.

**Holder background.** The empty holder is diamagnetic and nearly temperature-independent, $M_{holder} = -1.57 \times 10^{-5} + 2.8 \times 10^{-9}$ T emu at 500 Oe, which is ~1% of the sample signal at 2 K but ~33% at 300 K. In the isotherms it contributes $-1.1 \times 10^{-3}$ emu at 5 T (1.3% of the sample moment at 2 K) together with a hysteretic offset of about $\pm 1 \times 10^{-5}$ emu near zero field. Subtracting it raises the high-temperature $\chi T$ by about 50%; all data and fits discussed below are holder-corrected.

**Temperature dependence.** M(T) was measured at 500 Oe on zero-field-cooled warming (ZFC, 2 → 400 K) followed by field-cooled cooling (FC, 400 → 2 K), 1 K steps. M/H rises smoothly on cooling on both branches, with no cusp or kink that would mark a transition. After holder subtraction, the FC $\chi T$ is 6.2 $cm^3$ K $mol^{-1}$ at 400 K and 5.4 at 300 K, decreases to 1.8–2.1 between 20 and 50 K and to 1.43 at 2 K (Figure 3a,b). The uncoupled $Fe(III)_2Ni(II)$ limit ($g = 2$) is 9.75 $cm^3$ K $mol^{-1}$, so even at 400 K $\chi T$ is well below the free-spin value. This is the signature of antiferromagnetic exchange with excited levels spread over hundreds of kelvin. A Curie–Weiss fit of $\chi^{-1}(T)$ between 300 and 400 K gives an apparent Weiss temperature $\theta \approx -390$ K, with an apparent Curie constant above the spin-only value, showing that this range is not yet in the Curie–Weiss regime (Section 6).

The two branches are not identical. Between 50 and 300 K the ZFC $\chi T$ lies up to ~25% below FC ($\approx 1 \times 10^{-5}$ emu, largest at 100–150 K, closing near 300 K), and below 20 K it lies 6–14% above FC. The first difference has the form expected for a trace superparamagnetic phase with blocking temperatures up to ~300 K; the second is most likely an irreversible change of the sample (for example, loss of adsorbed guests) during the 400 K excursion. Neither is accompanied by an anomaly in $\chi T$. The exact-trimer model describes the FC branch (Section 5) but not the ZFC branch, which we therefore treat as history-dependent and do not analyze further.

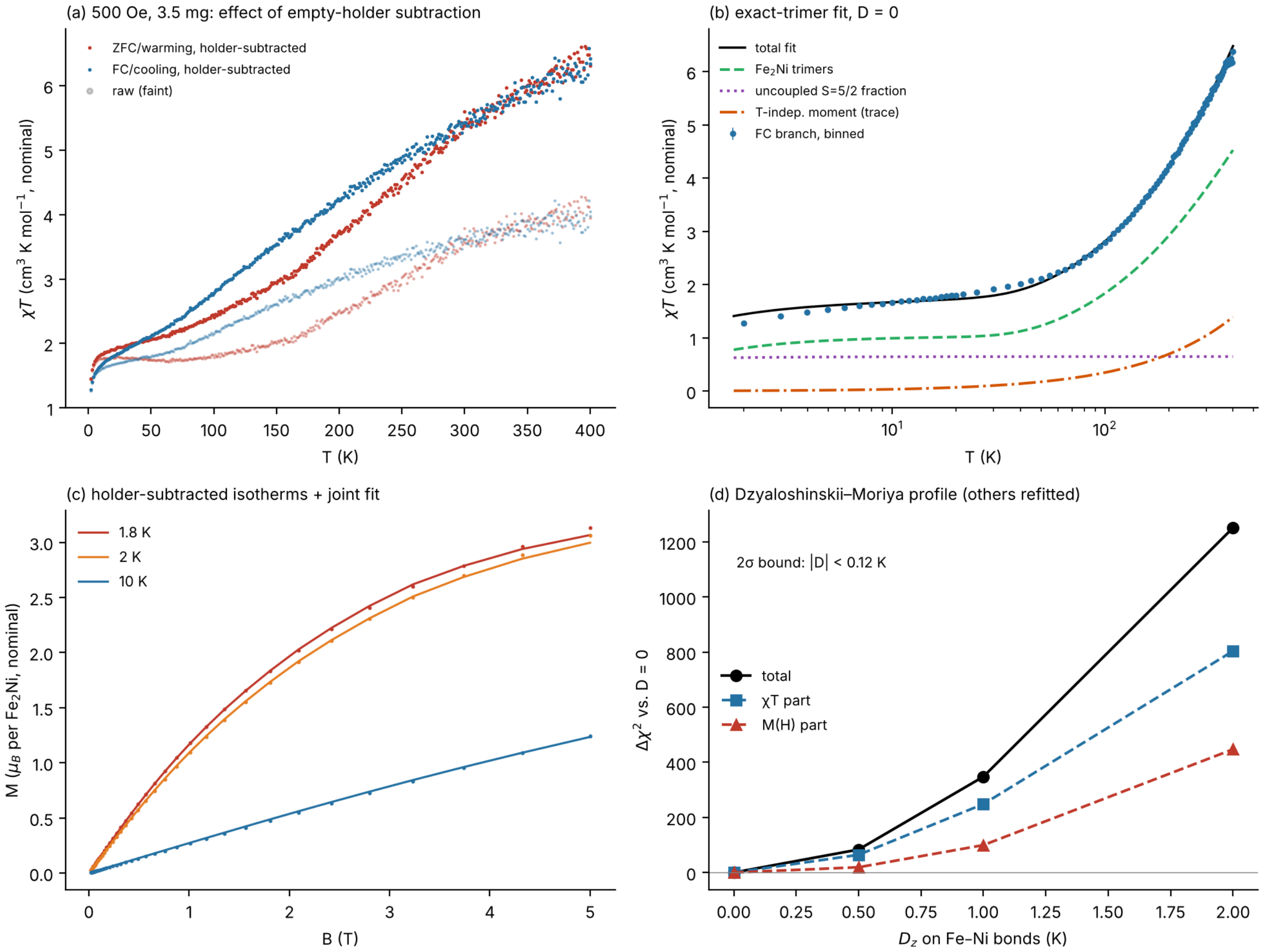

**Figure 3.** Magnetization data and the joint exact-trimer fit. (a) $\chi T$ versus T at 500 Oe on ZFC warming (red) and FC cooling (blue) after subtraction of the measured empty-holder signal; faint points are the same data before subtraction. (b) FC branch (1 K bins below 20 K, 5 K bins above; logarithmic T axis) with the joint fit (black) and its components: $Fe_2Ni$ trimers (green dashed), uncoupled $S = 5/2$ fraction (purple dotted) and the temperature-independent sample moment (orange dash-dotted). (c) Holder-subtracted isotherms at 1.8, 2 and 10 K (points, binned) with the joint fit (lines). (d) Increase of $\chi^2$ with the Fe–Ni Dzyaloshinskii–Moriya parameter $D_z$ (all other parameters refitted at each value) for the total fit and for its $\chi T$ and M(H) parts; the $2\sigma$ bound is $|D_1| < 0.12$ K. Data in (a)–(c) are in nominal units (Eq. 1).

**Field dependence.** Full loops (0 → +5 T → −5 T → +5 T) were measured at 1.8, 2 and 10 K on the same mounting. After holder subtraction, the 10 K isotherm has initial slope $\chi_{mol} = 0.150$ $cm^3$ $mol^{-1}$ (0.05–0.12

T), 10% below $\chi$(10 K) from the FC M(T) run (0.167 $cm^3$ $mol^{-1}$); this relative scale is carried as a fitted parameter (s = 1.07) in Section 5. The isotherms are sublinear at 1.8 and 2 K and unsaturated at 5 T, reaching 3.13, 3.06 and 1.24 $\mu_B$ per nominal $Fe_2Ni$ at 1.8, 2 and 10 K (Figure 3c). A 10% change in temperature, from 1.8 to 2 K, changes the low-field susceptibility by 10.5%, close to Curie behavior, while M at 2 K does not follow a single Brillouin function: free-spin models with any S from 1/2 to 5/2 and a Weiss correction leave rms residuals of 0.027–0.11 $\mu_B$, two to eight times larger than the trimer model (Section 5).

**Absence of ferromagnetic hysteresis.** Each loop shows a small inverted (clockwise) opening. Before holder subtraction the zero crossings are at +9.7 and −10.6 Oe (2 K) and ±15 Oe (10 K); after subtraction they are at +5.7 and −8.3 Oe (2 K) and +1.2 and −1.7 Oe (10 K). The remaining apparent remanence equals $\chi \times H_{off}$ (2 K: $3.3 \times 10^{-6}$ emu $Oe^{-1}$ × 6 Oe ≈ $2.0 \times 10^{-5}$ emu, as measured). This is the trapped-flux offset of the superconducting magnet after a high-field sweep, together with the holder offset already removed, not ferromagnetic remanence.

**Table 1.** Measured magnetic quantities after holder subtraction (nominal units, per $Fe_2Ni$ formula unit; FC branch unless stated).

| Quantity | Value | Comment |
| --- | --- | --- |
| $\chi T$ (400 K) | 6.2 $cm^3$ K $mol^{-1}$ (ZFC 6.4) | $\mu_{eff}$ = 7.0 $\mu_B$ |
| $\chi T$ (300 K) | 5.4 $cm^3$ K $mol^{-1}$ | $\mu_{eff}$ = 6.6 $\mu_B$ |
| $\chi T$ (20–50 K) | 1.8–2.1 $cm^3$ K $mol^{-1}$ | $\mu_{eff}$ = 3.8–4.1 $\mu_B$ |
| $\chi T$ (2 K) | 1.43 $cm^3$ K $mol^{-1}$ (ZFC 1.54) | $\mu_{eff}$ = 3.4 $\mu_B$ |
| Uncoupled $Fe(III)_2Ni(II)$ | 9.75 $cm^3$ K $mol^{-1}$ | $\mu_{eff}$ = 8.83 $\mu_B$ |
| Apparent $\theta$ (300–400 K) | ≈ −390 K | Curie–Weiss, Eq. (7) |
| $\chi_{mol}$ (10 K) | 0.150 (M(H)) / 0.167 (M(T)) $cm^3$ $mol^{-1}$ | relative scale s = 1.07 |
| M at 5 T (1.8 / 2 / 10 K) | 3.13 / 3.06 / 1.24 $\mu_B$ | unsaturated |
| Holder contribution | $-1.5 \times 10^{-5}$ emu (500 Oe); $-1.1 \times 10^{-3}$ emu (5 T) | measured, subtracted |
| ZFC–FC difference | $\leq 1 \times 10^{-5}$ emu, 50–300 K | trace phase; no $\chi T$ anomaly |
| Ordering transition | none, 1.8–400 K | no M(T) anomaly; no intrinsic hysteresis |

## 5. Trinuclear Exchange Model

**Spin Hamiltonian.** High-spin octahedral Fe(III) ($t_{2g}^3e_g^2$, $^6A_{1g}$) has S = 5/2 and a quenched orbital moment; Ni(II) ($t_{2g}^6e_g^2$, $^3A_{2g}$) has S = 1, with orbital effects entering only through $g_{Ni}$ and a zero-field splitting $D_{Ni}$. We use the isosceles-trimer Hamiltonian

$$
\begin{aligned}
\widehat{H} = -2J_1(\mathbf{S}_{Fe1} \cdot \mathbf{S}_{Ni} + \mathbf{S}_{Fe2} \cdot \mathbf{S}_{Ni}) - 2J_2\, \mathbf{S}_{Fe1} \cdot \mathbf{S}_{Fe2} + \\
\mathbf{D}_1 \cdot [(\mathbf{S}_{Fe1} - \mathbf{S}_{Fe2}) \times \mathbf{S}_{Ni}] + \mathbf{D}_2 \cdot (\mathbf{S}_{Fe2} \times \mathbf{S}_{Fe1}) + g\mu_B\, \mathbf{B} \cdot \mathbf{S}_{tot}
\end{aligned}
\tag{2}
$$

where J < 0 is antiferromagnetic and J and D are quoted as $E/k_B$ in kelvin (1 $cm^{-1}$ = 1.4388 K). The third and fourth terms are the Dzyaloshinskii–Moriya (DM) interactions[26,27] on the Fe–Ni and Fe–Fe edges. The mirror through Ni relates the two Fe–Ni bonds and forces their DM vectors into the antisymmetric combination written in Eq. (2), which changes the parity of $F = S_{Fe1} + S_{Fe2}$ and therefore couples the singlet and triplet levels discussed below. Because exchange and g are isotropic, the powder-averaged observables depend only on $|\mathbf{D}_1|$, $|\mathbf{D}_2|$ and their relative orientation; we take both along the normal to the trimer plane.

For $\mathbf{D} = 0$, Kambe coupling[19] of F ($F = 0, …, 5$) and $S = F + S_{Ni}$ gives 16 multiplets spanning all 108 states, with zero-field energies

$$\frac{E(F,S)}{k_B} = -J_1[S(S+1) - F(F+1) - 2] - J_2\left[F(F+1) - \frac{35}{2}\right] \qquad (3)$$

For $\mathbf{D} \neq 0$ (and for $g_{Ni} \neq 2$ or $D_{Ni} \neq 0$) the $108 \times 108$ Hamiltonian is diagonalized numerically, the powder susceptibility $\chi_{trimer}$ is obtained from the Kubo (Curie + van Vleck) expression, and M(H, T) is averaged over field directions (Supporting Information, Section S2). The two routes agree to machine precision for $\mathbf{D} = 0$.

**Data model and joint fit.** The FC $\chi T$ data (96 points in 1 K bins below 20 K and 5 K bins above) and all readings of the three isotherms with $|H| \geq 200$ Oe (584 readings; lower fields are affected by the trapped flux) were fitted simultaneously with

$$\chi T_{nom} = \frac{1}{n}\left[\chi_{trimer}T + C_{imp}\frac{T}{T-\theta} + \chi_d T\right] + \frac{M_0}{H}\frac{M_w}{m}\,T \qquad (4)$$

where $C_{imp} = 4.377c$ $cm^3$ K $mol^{-1}$ describes a fraction c of weakly coupled $S = 5/2$ spins per $Fe_2Ni$ (Weiss constant $\theta$; the same spins enter M(H) as a mean-field Brillouin function), $\chi_d = -1.6 \times 10^{-4}$ $cm^3$ $mol^{-1}$ is the fixed sum of core diamagnetism[25] and Ni(II) temperature-independent paramagnetism, $M_0$ is a temperature-independent sample moment at 500 Oe, and n is a global normalization shared by $\chi T$ and M(H) (true molar quantity = n × nominal). The isotherms carry an additional relative scale s. Starting points were varied to avoid local minima, and the lowest-$\chi^2$ solution is reported; uncertainties are from the Jacobian scaled by the reduced $\chi^2$.

**Table 2.** Best joint fit of FC $\chi T(T)$ and M(H) at 1.8, 2 and 10 K ($g = 2$, $\mathbf{D} = 0$).

| Parameter | Best fit | Formal s.e. | Systematic range |
| --- | --- | --- | --- |
| $J_1$ (Fe–Ni) | −142.7 K (−99.2 $cm^{-1}$) | 2.5 K | −113 to −157 K |
| $J_2$ (Fe–Fe) | −71.7 K (−49.9 $cm^{-1}$) | 1.3 K | −57 to −79 K |
| $\rho = J_2/J_1$ | 0.5027 | — | 0.502–0.505 |
| Lowest levels (F, S) | (1,0) at 0; (2,1) at 1.51 K; (3,2) at 147 K; (1,1) at 285 K | — | gap 0.3–1.6 K |
| c ($S = 5/2$ per $Fe_2Ni$) | 0.108 (5% of Fe) | 0.003 | 0.07–0.21 |
| $\theta$ | −0.06 K | 0.03 K | −1.2 to +0.3 K |
| $M_0$ (500 Oe) | $8.6 \times 10^{-6}$ emu ($\approx 3.5 \times 10^{-3}$ $cm^3$ $mol^{-1}$) | $0.5 \times 10^{-6}$ | required |
| n; s | 0.726; 1.068 | 0.007; 0.004 | n = 0.66–1.0 |
| $\lvert D_1 \rvert$, $\lvert D_2 \rvert$ | 0 (free fits converge to zero) | — | $\lvert D_1 \rvert < 0.12$ K ($2\sigma$) |
| Reduced $\chi^2$; M(H) rms | 1.28; 0.013 / 0.013 / 0.006 $\mu_B$ (1.8 / 2 / 10 K) | — | — |

The systematic range in Table 2 covers fixing $n = 1$ ($J_1 = -156$ K, gap 0.3–0.5 K), setting $M_0 = 0$ ($J_1 = -113$ K).The ratio $J_2/J_1 = 0.502–0.505$ is the robust result. We explicitly tested this by scaling the holder signal by ±10% and find $J_1$ changes by < 1 K, fixing $g_{Ni} = 2.2$ ($J_1 = -137$ K, $\chi^2 + 26$), and fitting M(H) $J_1$ fixed (gap 1.58 K). alternatives improves on the fit of Table 2, which we take as the final description.

**Frustration and the ground state.** For antiferromagnetic $J_1$ and $J_2$ the lowest level in each F manifold has $S = F - 1$, and from Eq. (3)

$$E_{\min}(F) = -2|J_1|\,F + |J_2|\,F(F + 1) + \text{const.} \qquad (5)$$

The ground-state spin therefore steps down as $\rho = J_2/J_1$ grows: (F, S) = (5, 4) for $\rho < 1/5$, (4, 3) for 1/5–1/4, (3, 2) for 1/4–1/3, (2, 1) for 1/3–1/2 and (1, 0) for 1/2–1 (Figure 4b). The collinear Fe↑Fe↑Ni↓ ferrimagnet implied by site-moment counting ($S = 4$) is the ground state only for $\rho < 1/5$. Here $\rho = 0.503$ places the cluster at the $S = 0/S = 1$ boundary, with singlet–triplet gap

$$\Delta = E(2,1) - E(1,0) = 2|J_1|\,(2\rho - 1) \qquad (6)$$

so that $\Delta \approx 1.5$ K is small even though $|J_1|$ is ~140 K; the $S = 4$ state lies ~870 K higher.

**Fit to M(H).** The isotherms test the low-energy spectrum directly (Figure 3c). At 1.8–10 K only the (1,0) singlet, the (2,1) triplet and the weakly coupled spins are populated, and the joint fit reproduces all three isotherms with rms deviations of 0.013, 0.013 and 0.006 $\mu_B$, with a ~2% excess remaining at 5 T at the lowest temperatures. At 2 K and 5 T the fitted moment per $Fe_2Ni$ is 2.33 $\mu_B$, divided into 1.80 $\mu_B$ from the trimers (field-polarized triplet) and 0.53 $\mu_B$ from the uncoupled fraction. Because $\Delta$ is only 1.5 K, the $M_S = -1$ triplet component crosses the singlet at $B_c \approx 1.1$ T (Figure 4a), and at 1.8–2 K the trimers already carry a large field-induced moment at a few tesla. The trimer moment is zero in the ground state and $g[S(S+1)]^{1/2} = 2.83$ $\mu_B$ in the $S = 1$ level.

**Dzyaloshinskii–Moriya interaction.** Because DM exchange directly mixes the near-degenerate singlet and triplet, even small $|\mathbf{D}_1|$ has a large effect: $|D_1| = 0.5$ K splits the triplet into $M_S = \pm 1$ at 2.0 K and $M_S = 0$ at 2.9 K, and $|D_1| = 1$ K raises them to 2.6 and 5.3 K (all other parameters refitted; Figure 4a). This suppresses the low-temperature susceptibility and the low-field magnetization that the data require: at fixed $J_1$ and $J_2$, $|D_1| = 1$ K lowers the trimer $\chi T$ at 2 K by 20% and $|D_1| = 2$ K by 47%, while leaving it nearly unchanged above 10 K (Supporting Information, Figure S3). Free fits drive $|D_1|$ and $|D_2|$ to zero from all starting points. With $|D_1|$ fixed and all other parameters refitted, $\chi^2$ rises by 83, 348 and 1251 for $|D_1| = 0.5$, 1 and 2 K, and both the $\chi T$ and M(H) contributions worsen (Figure 3d), giving $|D_1| < 0.12$ K ($2\sigma$), or $|D_1/J_1| < 10^{-3}$. DM exchange therefore does not improve the description of the data; within the single-$\rho$ trimer model it is small. A distribution of $\rho$ or Ni(II) anisotropy could mask a larger D, which a direct measurement of the anticrossing gap at $B_c$ would test (Section 6.6).

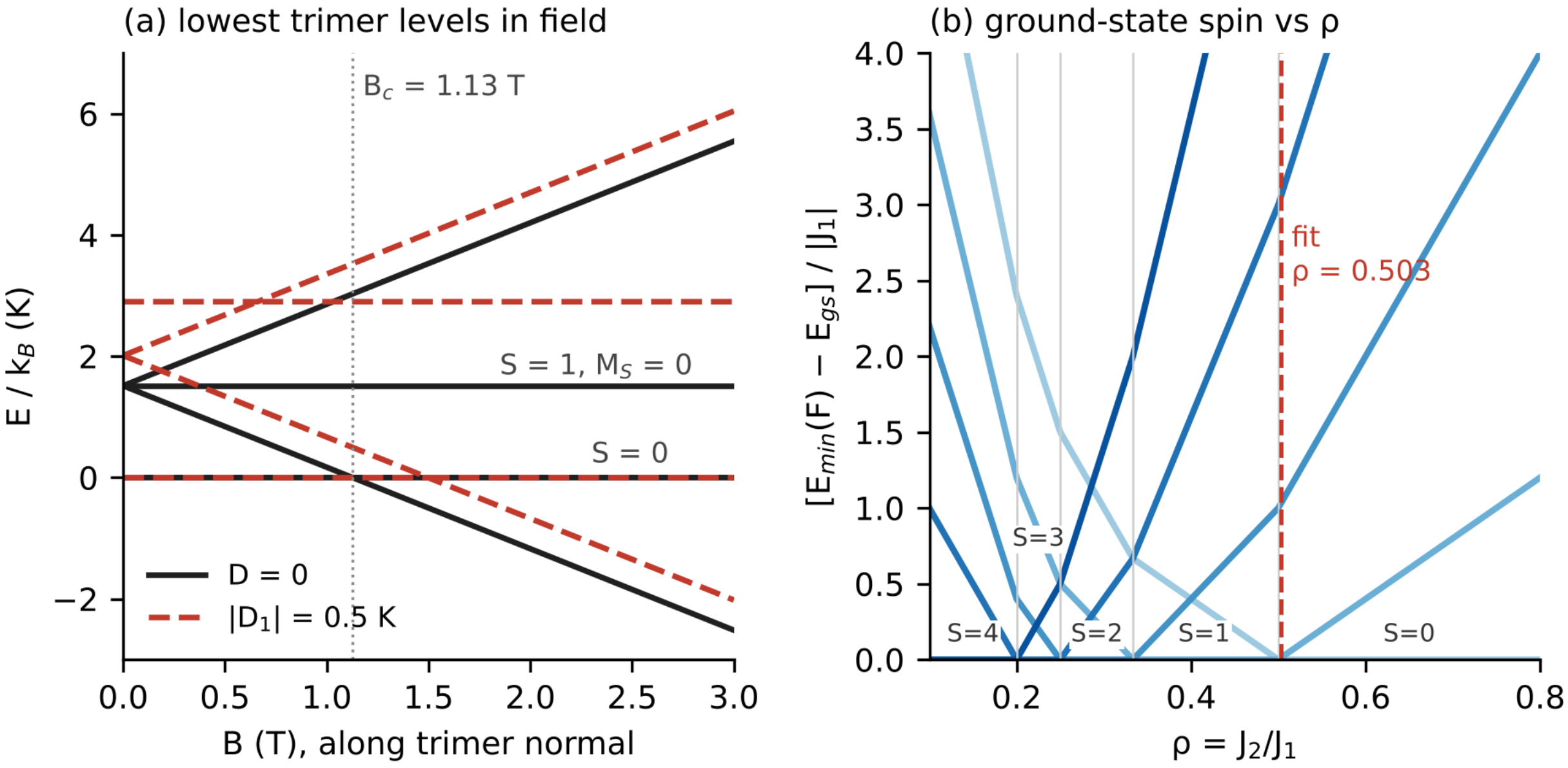

**Figure 4.** Low-energy spectrum of the fitted $Fe_2Ni$ trimer, calculated from Eq. (2) with the parameters of Table 2. (a) Zeeman diagram of the lowest levels for B along the trimer normal, without DM exchange (black) and with $|D_1| = 0.5$ K (red dashed; $J_1$, $J_2$ refitted). The $M_S = -1$ component of the $S = 1$ triplet crosses the $S = 0$ singlet at $B_c = \Delta/g\mu_B = 1.13$ T. For B parallel to $\mathbf{D}_1$, as drawn, the crossing remains exact; for other field directions DM exchange opens an anticrossing gap. (b) Lowest level of each F manifold, $(F, S = F - 1)$, relative to the ground state, as a function of $\rho = J_2/J_1$ (Eq. 5); line shading darkens from $F = 1$ to $F = 5$, grey lines mark the ground-state changes at $\rho = 1/5, 1/4, 1/3$ and $1/2$, and the dashed line is the fitted $\rho = 0.503$, at the $S = 0/S = 1$ boundary.

## 6. Discussion: Magnetism of $Fe_2Ni$-BDC in the Context of MOF Magnets

Since these are the first magnetic data on this framework, the discussion below interprets the final fit on its own terms and places it within the general phenomenology of MOF magnets; no direct comparison with earlier measurements on the same compound is possible.

**6.1 Classification of the magnetic state.** Thorarinsdottir and Harris[7] distinguish ferromagnets, antiferromagnets, ferrimagnets and canted antiferromagnets, all of which exist only below a critical temperature $T_c$ set by the strength of exchange and the number of nearest-neighbor spins. Above $T_c$ the susceptibility follows the Curie–Weiss law

$$\chi_M = \frac{C}{T - \theta}, \qquad f = \frac{|\theta|}{T_c} \qquad (7)$$

where $\theta < 0$ signals net antiferromagnetic interactions and f is the empirical frustration index; $f > 10$ is usually taken as strong frustration.[7] The review lists the experimental signatures of order: a sharp rise (ferro/ferrimagnet) or fall (antiferromagnet) of $\chi_M$ at $T_c$; a minimum followed by an upturn in $\chi_M T$ for ferrimagnets and canted antiferromagnets; bifurcation of field-cooled and zero-field-cooled curves; remanence and coercivity; a sigmoidal (metamagnetic) M(H); peaks in $\chi'$ and $\chi''$; and frequency-dependent ac peaks for spin glasses. $Fe_2Ni$-BDC shows none of the defining features between 1.8 and 400 K. $\chi T$ decreases monotonically on cooling with no minimum or upturn, M(H) is smooth and sublinear, and the only loop opening is an instrumental flux offset. The ZFC/FC difference of Section 4 is small ($\leq 1 \times 10^{-5}$ emu), has no associated $\chi T$ anomaly, and has the opposite sign below 20 K to that of a spin glass or canted antiferromagnet; we attribute it to a trace phase and to sample history rather than to order of the framework. This assignment should be confirmed by ZFC/FC measurements at 100 Oe and 1 T and an M(H) loop at 300 K. The apparent $\theta \approx -390$ K together with $T_c < 1.8$ K formally gives $f > 200$, far above typical MOF values ($f \approx 7$–20 in the spin-frustrated frameworks compiled in ref 7). In this material, however, $\theta$ measures the intra-cluster couplings $J_1$ and $J_2$, not frustration of an extended lattice: the large f reflects that strong exchange is confined to zero-dimensional units. The correct description is therefore not an ordered magnet but a gapped cluster (molecular) paramagnet.

**6.2 Ferrimagnet expected, singlet found.** Unequal antiparallel spins normally give ferrimagnetism, and the review stresses that a ferrimagnet behaves much like a ferromagnet because it keeps a net moment.[7] The $Fe_2Ni$ unit, with two $S = 5/2$ ions antiparallel to one $S = 1$ ion, looks like a molecular ferrimagnet with $S = 4$, and this is the picture implied by AI-predicted collinear site moments. The data instead show that the triangle is frustrated: $J_1$ favors Fe antiparallel to Ni, $J_2$ favors the two Fe antiparallel to each other, and both cannot be satisfied. With $\rho = 0.503$, Eq. (5) selects $F = 1$, $S = 0$. Thorarinsdottir and Harris note that compounds with one dominant exchange pathway order at higher $T_c$ than those with several competing pathways, because “different interactions commonly act in opposing directions”.[7] The $Fe_2Ni$ trimer is the limiting case of this rule: two comparable antiferromagnetic pathways on a triangle cancel the cluster moment almost exactly.

**6.3 Superexchange pathways.** The Goodenough–Kanamori rules summarized in ref 7 predict strong antiferromagnetic coupling between singly occupied, symmetry-compatible d orbitals (M–O–M $\approx 180°$) and weak ferromagnetic coupling for orthogonal orbitals ($\approx 90°$).[21,22] In the $\mu_3$-O unit the M–O–M angle is ~120°, and both Fe(III) ($d^5$) and Ni(II) ($d^8$) carry half-filled $e_g$ orbitals that overlap with the oxide p orbitals. The $\sigma$ pathway is therefore antiferromagnetic for both edges. The Fe–Fe edge adds half-filled $t_{2g}$ ($\pi$) overlap that is absent for Ni(II), whose $t_{2g}$ shell is full, which explains why $J_1$ and $J_2$ are of similar size rather than $J_2$ being negligible. The two syn,syn carboxylate bridges on each edge are three-atom M–O–C–O–M paths and add further, weaker antiferromagnetic coupling.[7] The fitted couplings are $|J_1| \approx 99$ $cm^{-1}$ and $|J_2| \approx 50$ $cm^{-1}$ (systematic range $|J_1| = 79$–109 $cm^{-1}$). These values lie above the few-tens-of-$cm^{-1}$ range typical of molecular $Fe(III)_3(\mu_3\text{-}O)$ carboxylates;[18,23] broken-symmetry DFT on the relaxed structure would test whether the shorter M–O($\mu_3$) contacts of the framework account for the difference. The ratio $\rho$ and the small gap, which control the physics, are robust.

**6.4 Why there is no long-range order.** In mean-field theory for the Hamiltonian of Eq. (2) applied to a lattice of spins S with z neighbors,

$$k_B T_c = \frac{2z|J|\,S(S+1)}{3} \qquad (8)$$

so $T_c$ scales with the exchange constant and the coordination number, as emphasized in ref 7. In $Fe_2Ni$-BDC the large $J_1$ and $J_2$ act only within clusters, and the relevant inter-cluster coupling $J'$ passes through the full 1,4-BDC linker (an M–O–C–$C_6H_4$–C–O–M path, ~10 Å). Ref 7 notes that coupling falls steeply with the number of bridging atoms and that, for conjugated linkers, spin polarization favors antiferromagnetic or ferromagnetic alignment for even or odd numbers of $\pi$-path atoms. Through para-phenylene dicarboxylates $J'$ is typically a fraction of a kelvin. Moreover, a singlet ground state has no moment to order; ordering requires the inter-cluster coupling to overcome the gap, roughly

$$z|J'| \gtrsim \Delta \qquad (9)$$

For $\Delta \approx 1.5$ K and $z = 3–6$ this needs $|J'| \approx 0.25–0.5$ K, at the upper end of what BDC is expected to transmit. The small fitted Weiss constant of the uncoupled fraction ($\theta \approx -0.1$ K) is consistent with weak inter-cluster coupling. The material is therefore a gapped quantum paramagnet down to 1.8 K, and $T_{order} < 1.8$ K if it orders at all; because the gap is small, zero-field order below 1 K cannot be excluded and should be tested.

The comparison with other terephthalate frameworks in ref 7 makes the role of the building unit explicit. When BDC links infinite chains of corner-sharing octahedra with M–O–M bridges, order appears at substantial temperatures: $T_N = 95$ K for V(III)(OH)(BDC) (MIL-47as), 75 K for V(IV)O(BDC) (MIL-47) and 65 K for Cr(III)(OH)(BDC) (MIL-53as). The Fe(III) analogue MIL-82, with partially protonated benzenetetracarboxylate, orders only at 5.5 K, and Mn(II) terephthalates built from layers or small clusters order at 4–6.5 K or form spin glasses.[7] In each case the one-dimensional inorganic chain carries the strong exchange and BDC supplies only weak interchain coupling. Our compound sits at the opposite, zero-dimensional extreme: strong exchange is confined to trimers, and the BDC network supplies only weak inter-trimer coupling.

**6.5 Anisotropy, antisymmetric exchange and the paramagnetic fraction.** Ref 7 notes that bridges lacking an inversion center generally allow Dzyaloshinskii–Moriya exchange, which produces canting in ordered frameworks. In a singlet-ground-state cluster, DM terms instead mix $S = 0$ and $S = 1$ states. For the $Fe_2Ni(\mu_3\text{-}O)$ triangle this mixing is first order and strongly constrained by the data: $|D_1| < 0.12$ K, three orders of magnitude below $|J_1|$ (Section 5). The zero-field splitting of Ni(II) is not resolved either: with $g_{Ni} = 2.2$ a free $D_{Ni}$ refines to $-0.8 \pm 29$ K without improving the fit. The isotropic trimer model with $g = 2$ already reproduces the 2 K isotherm to within ~2% at 5 T, so no additional anisotropic term is required by the present data. About 0.11 $S = 5/2$ equivalents per $Fe_2Ni$ (5% of Fe) behave as weakly coupled spins. Plausible sources are $Fe_3$ and $FeNi_2$ trimers from a statistical metal distribution, terminal-site defects or a minor Fe-rich phase. Mössbauer spectroscopy and Fe/Ni K-edge XAS can separate these. The fit also requires a global normalization $n = 0.73$, i.e. the measured moment is 1.38 times what 3.5 mg of guest-free $C_{24}H_{12}Fe_2NiO_{15}$ can produce. The likely origin is the Fe-rich additional paramagnetic phase. This extra admixture of paramagnetic phase only weakly affects the extracted values of $J_1$, $J_2$, $\rho$ and $\Delta$ (Table 2).

**6.6 Field-induced level crossing.** The triplet $M_S = -1$ component crosses the singlet at

$$B_c = \frac{\Delta}{g\mu_B} \approx 1.1 \text{ T} \qquad (10)$$

for $\Delta = 1.5$ K (Figure 4a). Near $B_c$ the ground state of each trimer becomes a nearly degenerate singlet–triplet doublet, and even weak $J'$ can drive field-induced order of the triplon-condensation type known from dimer magnets.[24] For field directions other than along $\mathbf{D}_1$, any DM interaction turns this crossing into an anticrossing with a gap proportional to $|D_1|$, so a direct measurement near $B_c$ simultaneously tests $\Delta$ and the DM bound. With $B_c \approx 1$ T, this is the most accessible route to cooperative magnetism in this compound and can be tested by $^3He$ magnetometry or heat capacity between 0.3 and 1.8 K in fields of 0–2 T.

**6.7 Lessons for AI-guided discovery.** The prediction was correct in two respects. It selected a composition that forms readily under standard solvothermal conditions, and it correctly predicted large local moments on both metals: the data require high-spin Fe(III), $S = 5/2$, and Ni(II), $S = 1$. To our knowledge this is the first magnetic characterization of this $Fe_2Ni$ carboxylate framework. The prediction did not capture the collective state, because site moments do not determine exchange signs or frustration. The design strategies highlighted by Thorarinsdottir and Harris[7] translate directly into screening criteria for the next generation of the database: (i) favor extended M–O–M chains or layers over discrete clusters when bulk order is the goal; (ii) favor short or radical linkers that raise $J'$; (iii) include computed exchange constants (broken-symmetry DFT+U or ML-predicted J) and rank clusters by ground-state spin and $\rho$; and (iv) use postsynthetic metal exchange, also discussed in ref 7, to tune $\rho$ within a fixed framework. Conversely, clusters tuned to a level crossing, as found here, are attractive in their own right as field-addressable molecular spin states.

## 7. Magnetometry and Computational Methods

**Magnetometry.** Measurements were made in the Jain group (UConn Physics/IMS) with the VSM option connected to a Quantum Design DynaCool system on a 3.5 mg powder sample. M(T) was recorded at 500 Oe on ZFC warming from 2 to 400 K and FC cooling from 400 to 2 K in 1 K steps. M(H) loops were recorded at 1.8, 2 and 10 K as $0 \rightarrow +5$ T $\rightarrow -5$ T $\rightarrow +5$ T. The empty holder (187.2 mg) was measured under the same M(T) protocol and at 1.8 and 2 K in field.

**Data reduction.** The holder M(T) was fitted with a straight line and subtracted point by point. The 1.8 and 2 K holder loops coincide within noise, and the holder M(T) is temperature-independent, so the 2 K holder loop was interpolated branch by branch and subtracted from all three sample loops. FC $\chi T$ was averaged in 1 K bins below 20 K and 5 K bins above (96 points), with uncertainties combining the instrumental noise and a 1% systematic floor. Isotherm readings with $|H| \geq 200$ Oe (584 readings) were used directly, symmetrized as $M(|H|)$, with uncertainty 0.5% + 0.002 $\mu_B$ and weight 1/2 to account for the four repeated branches.

**Spin-model calculations.** Eq. (2) was evaluated both in the coupled (F, S) basis (16 multiplets, 108 states) and, for $\mathbf{D} \neq 0$, $g_{Ni} \neq 2$ or $D_{Ni} \neq 0$, by diagonalizing the full $108 \times 108$ product-basis Hamiltonian; the powder susceptibility includes van Vleck terms, and at zero exchange it gives $\chi T = 9.754$ $cm^3$ K $mol^{-1}$. M(H) was powder-averaged with six Gauss–Legendre nodes in $\cos \vartheta$, using the lowest 40 eigenstates (validated against the full basis to $< 10^{-4}$ $\mu_B$). Parameters were obtained by weighted nonlinear least squares (SciPy) from several starting points; DM was assessed by free fits and by a profile in $|D_1|$ with all other parameters refitted. The level diagrams of Figure 4 and the model curves of Supporting Information Figure S3 were calculated from Eq. (2) with the fitted parameters. Explicit expressions, consistency checks, model comparisons and the full set of fits are given in Supporting Information, Sections S2–S4. Scripts and processed data are available from the authors.

## 8. Conclusions

An $Fe_2Ni$ terephthalate MOF proposed by the Doublet Labs AI platform was synthesized by a simple solvothermal route and shown to be magnetic. Its composition and trinuclear $Fe_2Ni(\mu_3\text{-}O)$ chemistry match $Fe_2Ni$-MIL-88B, for which no magnetic data have been reported; the measurements presented here are therefore the first magnetic results on this framework. Magnetization data from 1.8 to 400 K and up to 5 T, corrected for a measured holder background, are reproduced by an exact trimer model with antiferromagnetic $J_1$(Fe–Ni) = $-143 \pm 15$ K and $J_2$(Fe–Fe) = $-72 \pm 8$ K, a robust ratio $J_2/J_1 = 0.503$, and an $S = 0$ ground state with an $S = 1$ level only ~1.5 K above it. Symmetry-allowed Dzyaloshinskii–Moriya exchange does not improve the fit and is bounded to $|D| < 0.12$ K. In the classification of Thorarinsdottir and Harris[7], the material is not an ordered MOF magnet but a frustrated, gapped cluster paramagnet whose strong exchange is confined to zero-dimensional units, with a predicted field-induced singlet–triplet crossing near 1.1 T. The natural next steps are ZFC/FC measurements to identify the trace phase, sub-kelvin measurements near 1 T, and Mössbauer and XAS for site speciation. More broadly, the result shows that AI screening already identifies synthesizable magnetic frameworks, and that adding exchange-aware descriptors is the key step toward predicting ordered MOF magnets.

## Acknowledgments

We are grateful to M. Månsson, A. Tyner, J. Sassa for useful discussions.

Data availability. Data, fits and parameters extraction are available from authors upon reasonable request. Magnetic MOF data is the database of Doublet Labs, Inc.

# Supporting Information

## AI-Guided Discovery of Magnetism in a Trinuclear $Fe_2Ni$ Metal–Organic Framework

Thilini.M.Dinamithra, Avinash Pathapati, [Graduate student, TBD], Raman Mishra, J. N. Hohman, Menka Jain, and Alexander V. Balatsky

## S1 Experimental Procedure for Synthesis of $Fe_2NiH_{12}(C_8O_5)_3$

### *Materials*

Iron(III) nitrate nonahydrate ($Fe(NO_3)_3 \cdot 9H_2O$, 98%) nickel(II) chloride hexahydrate ($NiCl_2 \cdot 6H_2O$, 98%), terephthalic acid ($C_8H_6O_4$, 98%), N,N-dimethylformamide (DMF, anhydrous, 99.8%), hydrochloric acid (HCl, 37 wt%), absolute ethanol ($C_2H_5OH$, 99.8%) and acetone ($C_3H_6O$, 99.5%) were purchased from Sigma-Aldrich and used as received without further purification.

### *Synthesis of $Fe_2NiH_{12}(C_8O_5)_3$ MOF (without HCl)*

In a typical synthesis, $Fe(NO_3)_3 \cdot 9H_2O$ (0.667 mmol, 269.3 mg) and $NiCl_2 \cdot 6H_2O$ (0.333 mmol, 79.2 mg) were dissolved in 10 mL of N,N-dimethylformamide (DMF) under stirring for 10 min, maintaining the Fe:Ni molar ratio of 2:1. Separately, terephthalic acid (TPA, 1.0 mmol, 166.1 mg) was dissolved in 5 mL of DMF with sonication and added gradually to the metal salt solution under continuous stirring. After stirring for 30 min, the mixture was transferred into a 25 mL Teflon vial, and it was kept inside the stainless-steel autoclave and heated at 160 °C for 24 hours and 72 hours. After cooling to room temperature, the solid product was collected by centrifugation, washed three times with DMF (10 mL each) to remove unreacted TPA and three times with ethanol (10 mL each), and dried at 60 °C overnight (yield 100 mg).

### *Synthesis of $Fe_2NiH_{12}(C_8O_5)_3$ MOF in the presence of HCl*

The HCl-modulated samples were prepared following the same procedure, except for the addition of hydrochloric acid and the reaction conditions. After the metal salts and TPA were mixed in DMF (15 mL) as described above, concentrated HCl (37 wt%, ~12 M) was added dropwise under stirring in an amount corresponding to 1.0 molar equivalent (83 μL) relative to the total metal content, giving a final HCl concentration of approximately 0.066 M. A control sample without HCl was prepared under identical conditions. The mixtures were stirred for a further 10 min, sealed in 25 mL Teflon-lined autoclaves and heated at 160 °C for 24 hours and 72 hours. The products were collected, washed and dried as described above.

### *XRD patterns of the synthesized MOF*

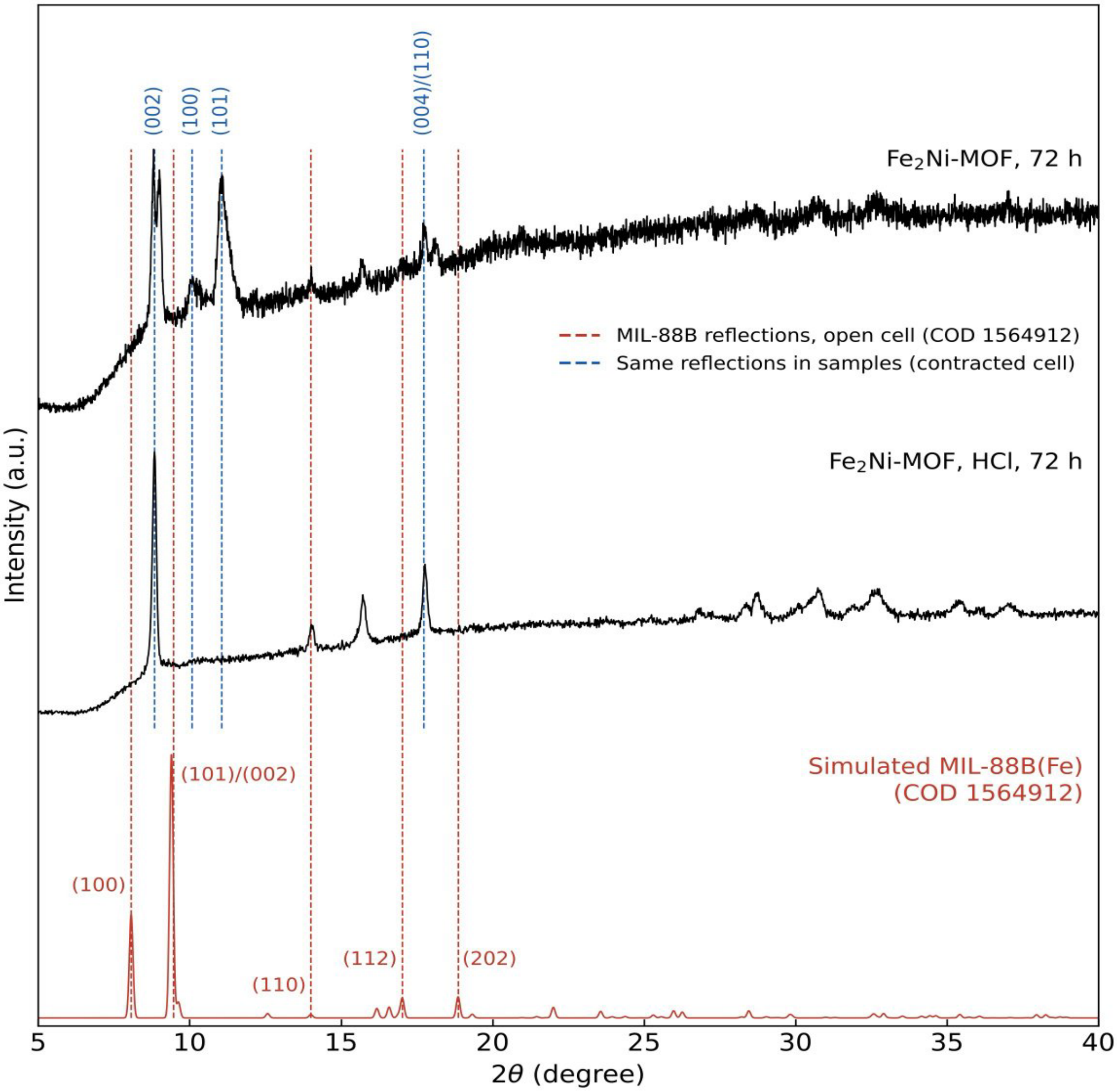

(002)
(100)
(101)
(004)/(110)
$Fe_2Ni$-MOF, 72 h
MIL-88B reflections, open cell (COD 1564912)
Same reflections in samples (contracted cell)
$Fe_2Ni$-MOF, HCl, 72 h
Simulated MIL-88B(Fe)
(COD 1564912)
(101)/(002)
(100)
(110)
(112)
(202)
Intensity (a.u.)
5 10 15 20 25 30 35 40
$2\theta$ (degree)

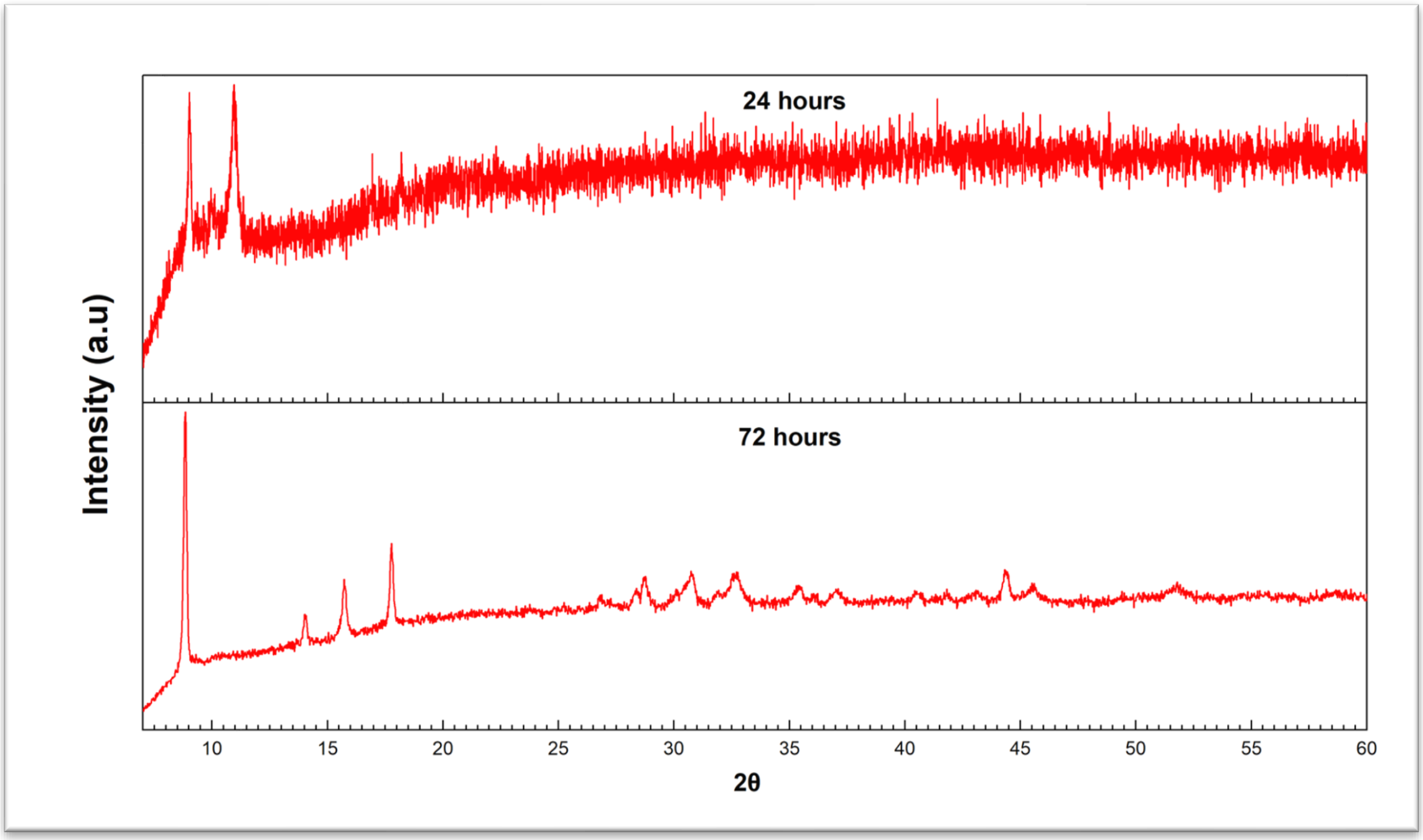

**Figure S1.** Top: PXRD patterns of the $Fe_2NiH_{12}(C_8O_5)_3$ samples at 160 °C and simulated MIL-88B structure. Bottom: PXRD patterns of the $Fe_2NiH_{12}(C_8O_5)_3$ samples at 160 °C for 24 hrs(top panel) and 72 hrs (bottom panel).

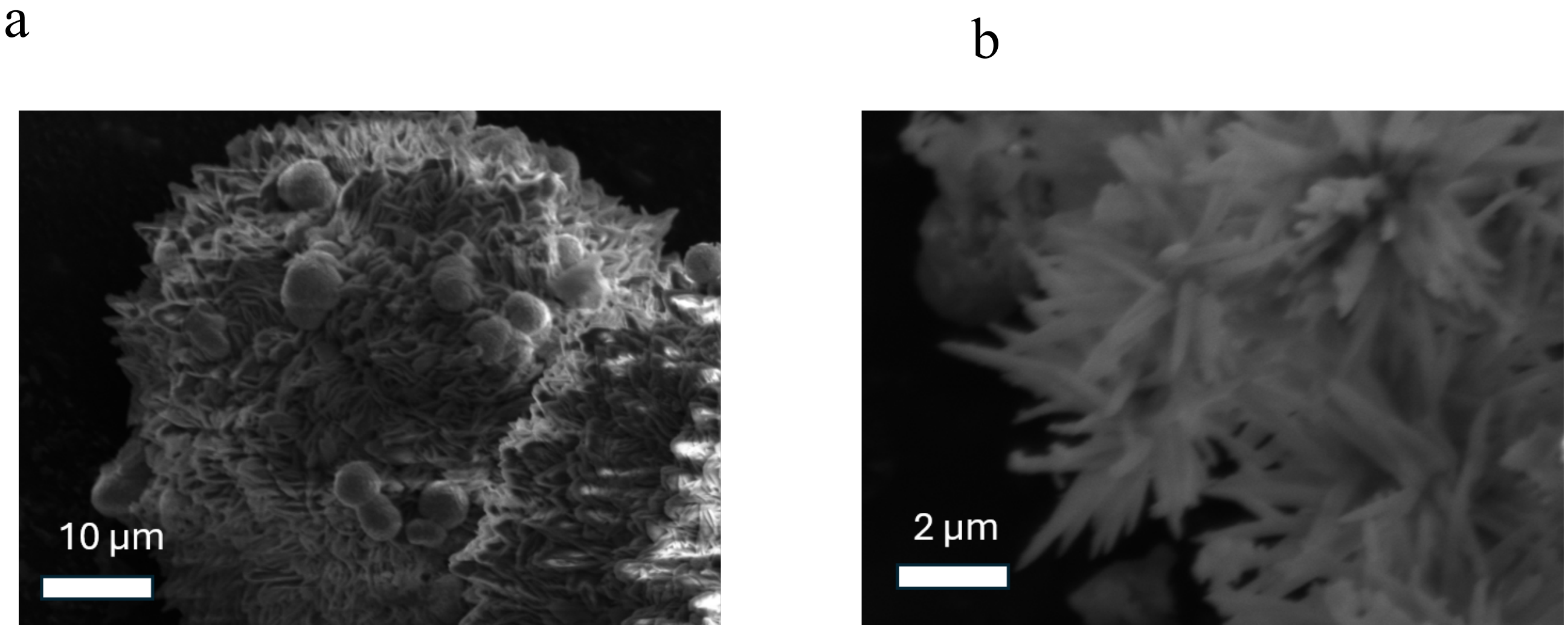

**Figure S2.** SEM images of the Fe2NiH12(C8O5)3 samples synthesized in the a) absence of HCl and b) in the presence of (1.0 molar equivalent permetal) at 160 C for 72hrs.

# S2. Spin-Model Calculations and Fitting Procedure

This section gives the full details of the spin-model calculations summarized in Sections 5 and 7 of the main text. Equations (S1)–(S18) define the Hilbert space, the two equivalent ways of evaluating Eq. (2), the extension to Dzyaloshinskii–Moriya (DM) exchange, $g_{Ni} \neq 2$ and $D_{Ni} \neq 0$, the powder averages, and the weighted least-squares procedure. All energies are expressed as $E/k_B$ in kelvin, all magnetic fields B in tesla, and all susceptibilities per mole of $Fe_2Ni$ formula units.

## S2.1 Hilbert space and spin operators

Each $Fe_2Ni(\mu_3\text{-}O)$ cluster carries two high-spin Fe(III) ions, $S_{Fe1} = S_{Fe2} = 5/2$, and one Ni(II) ion, $S_{Ni} = 1$. The uncoupled product basis

$$|m_1, m_2, m_3\rangle = |S_{Fe}, m_1\rangle \otimes |S_{Fe}, m_2\rangle \otimes |S_{Ni}, m_3\rangle, \qquad m_{1,2} = -5/2, \ldots, 5/2, \quad m_3 = -1,0,1 \qquad (S1)$$

has dimension

$$N = (2S_{Fe} + 1)^2(2S_{Ni} + 1) = 6 \times 6 \times 3 = 108 \qquad (S2)$$

Single-ion operators are built from the standard matrix elements

$$\langle S, m \mid S_z \mid S, m\rangle = m \qquad (S3a)$$

$$(S_x + iS_y)|S, m\rangle = \sqrt{(S - m)(S + m + 1)}\,|S, m + 1\rangle \qquad (S3b)$$

and embedded in the 108-dimensional space by Kronecker products, for example $S_{Fe1,\alpha} = S_\alpha \otimes 1_6 \otimes 1_3$ ($\alpha$ = x, y, z).

## S2.2 Coupled (F, S) basis for D = 0 and isotropic g = 2

For the isotropic part of Eq. (2) we use Kambe’s vector-coupling scheme.[1] The two Fe spins are first coupled to an intermediate spin F, and F is then coupled to the Ni spin to give the total spin S:

$$\mathbf{F} = \mathbf{S}_{Fe1} + \mathbf{S}_{Fe2}, \quad F = 0, \ldots, 5; \qquad \mathbf{S} = \mathbf{F} + \mathbf{S}_{Ni}, \quad S = |F - 1|, \ldots, F + 1 \qquad (S4)$$

Using $2\mathbf{S}_{Fe1} \cdot \mathbf{S}_{Fe2} = F(F+1) - 2S_{Fe}(S_{Fe}+1)$ and $2\mathbf{F} \cdot \mathbf{S}_{Ni} = S(S+1) - F(F+1) - S_{Ni}(S_{Ni}+1)$, the exchange part of Eq. (2) is diagonal in $|F, S, M_S\rangle$:

$$E(F, S) = -J_1[S(S + 1) - F(F + 1) - S_{Ni}(S_{Ni} + 1)] - J_2[F(F + 1) - 2S_{Fe}(S_{Fe} + 1)] \qquad (S5)$$

which is Eq. (3) of the main text. The 16 allowed (F, S) pairs and their degeneracies are listed in Table S1; $\Sigma(2S+1) = 108$ recovers the full space of Eq. (S2).

**Table S1.** Multiplets of the $Fe(III)_2Ni(II)$ trimer in the coupled basis.

| F | Allowed S | Number of multiplets | States, $\Sigma(2S+1)$ |
| --- | --- | --- | --- |
| 0 | 1 | 1 | 3 |
| 1 | 0, 1, 2 | 3 | 9 |
| 2 | 1, 2, 3 | 3 | 15 |

| F | Allowed S | Number of multiplets | States, Σ(2S+1) |
| --- | --- | --- | --- |
| 3 | 2, 3, 4 | 3 | 21 |
| 4 | 3, 4, 5 | 3 | 27 |
| 5 | 4, 5, 6 | 3 | 33 |
| Total | | 16 | 108 |

When $g_{Fe} = g_{Ni} = g$ and $\mathbf{D} = 0$, the Zeeman term $g\mu_B\mathbf{B}\cdot\mathbf{S}_{tot}$ commutes with the exchange Hamiltonian, each multiplet splits linearly in field,

$$E(F,S,M_S;B) = E(F,S) + g\,\mu_B B\,M_S/k_B, \qquad M_S = -S,\ldots,S \qquad (S6)$$

and the zero-field susceptibility reduces to the Curie sum over multiplets:[2]

$$\chi_{trimer}T = \frac{N_A\mu_B^2 g^2}{3k_B}\,\frac{\sum_{F,S}(2S+1)\,S(S+1)\,e^{-E(F,S)/T}}{\sum_{F,S}(2S+1)\,e^{-E(F,S)/T}} \qquad (S7)$$

The magnetization follows exactly from the Zeeman levels of Eq. (S6):

$$M_{trimer}(B,T) = -N_A\,g\,\mu_B\,\frac{\sum_{F,S,M_S} M_S\,e^{-E(F,S,M_S;B)/T}}{\sum_{F,S,M_S} e^{-E(F,S,M_S;B)/T}} \qquad (S8)$$

## S2.3 Full product-basis diagonalization: DM exchange, $g_{Ni} \neq 2$ and $D_{Ni} \neq 0$

The general Hamiltonian is

$$\hat{H} = \hat{H}_{iso} + \mathbf{D}_1\cdot[(\mathbf{S}_{Fe1} - \mathbf{S}_{Fe2})\times\mathbf{S}_{Ni}] + \mathbf{D}_2\cdot(\mathbf{S}_{Fe2}\times\mathbf{S}_{Fe1}) + D_{Ni}\left(S_{Ni,z}^2 - 2/3\right) + \mu_B\,\mathbf{B}\cdot\hat{\mathbf{m}} \qquad (S9)$$

with $\hat{H}_{iso}$ the exchange part of Eq. (2) and the reduced moment operator

$$\hat{\mathbf{m}} = g_{Fe}(\mathbf{S}_{Fe1} + \mathbf{S}_{Fe2}) + g_{Ni}\,\mathbf{S}_{Ni}, \qquad g_{Fe} = 2 \qquad (S10)$$

**Symmetry of the DM terms.** The isosceles $Fe_2Ni(\mu_3\text{-}O)$ triangle has no inversion center, so DM exchange is allowed on all three edges.[4,5] The mirror plane through Ni perpendicular to the Fe–Fe edge maps (Fe1, Ni) onto (Fe2, Ni). For a DM vector normal to the trimer plane (which lies in the mirror) this forces $\mathbf{D}(Fe2,Ni) = -\mathbf{D}(Fe1,Ni)$, i.e. the antisymmetric combination $(\mathbf{S}_{Fe1} - \mathbf{S}_{Fe2}) \times \mathbf{S}_{Ni}$ of Eq. (S9). The in-plane component perpendicular to Fe–Fe obeys the same rule, while the in-plane component along Fe–Fe would enter symmetrically. The antisymmetric operator is odd under Fe1 ↔ Fe2 and therefore changes the parity of F; it couples the (F, S) = (1, 0) ground state to the (2, 1) triplet at first order. With isotropic exchange and isotropic g, a global spin rotation maps an in-plane $\mathbf{D}_1$ onto an out-of-plane $\mathbf{D}_1$ with identical spectra (verified numerically) and therefore identical powder observables, so only $|\mathbf{D}_1|$, $|\mathbf{D}_2|$ and their relative orientation matter. We take both along the plane normal z.

**Kubo susceptibility.** For $\mathbf{D} \neq 0$, $g_{Ni} \neq g_{Fe}$ or $D_{Ni} \neq 0$, S is no longer a good quantum number. The zero-field part of Eq. (S9) is written as a 108 × 108 Hermitian matrix in the basis of Eq. (S1) and diagonalized numerically, $\hat{H}_0|n\rangle = E_n|n\rangle$. The static linear-response susceptibility along $\alpha = x, y, z$ is

$$\chi_{\alpha\alpha}(T) = \frac{N_A \mu_B^2}{k_B Z} \sum_n e^{-E_n/T} \left[ \frac{1}{T} \sum_{m:\,E_m = E_n} |\langle n|\hat{m}_\alpha|m\rangle|^2 + 2 \sum_{m:\,E_m \neq E_n} \frac{|\langle n|\hat{m}_\alpha|m\rangle|^2}{E_m - E_n} \right] \qquad (S11)$$

where $Z = \Sigma_n \exp(-E_n/T)$. The first term is the Curie contribution from degenerate levels ($|E_m - E_n| < 10^{-6}$ K) and the second the van Vleck contribution. For a powder,

$$\chi_{trimer} = 1/3 \left( \chi_{xx} + \chi_{yy} + \chi_{zz} \right) \qquad (S12)$$

**Powder-averaged magnetization.** For finite B the field direction $\mathbf{n} = (\sin \vartheta, 0, \cos \vartheta)$ matters when $\mathbf{D} \neq 0$ or $D_{Ni} \neq 0$. For axial anisotropy (z-oriented $\mathbf{D}$ or $D_{Ni}$) the azimuth is irrelevant, and the Hamiltonian is invariant under $B \rightarrow -B$ combined with time reversal, so

$$M(B,T) = N_A \mu_B \int_0^1 \langle -\hat{m} \cdot \mathbf{n} \rangle_{B,T} \, d(\cos\vartheta) \approx N_A \mu_B \sum_{k=1}^{6} w_k \, \langle -\hat{m} \cdot \mathbf{n}_k \rangle_{B,T} \qquad (S13)$$

with six Gauss–Legendre nodes. For each field the Zeeman problem was solved in the subspace of the 40 lowest zero-field eigenstates (all levels below ~800 K). For $J_1 = -140$ K, $J_2 = -71$ K and $|D_1| = 0, 5$ K, and for $J_1 = -60$ K, $J_2 = -31$ K and $|D_1| = 10$ K, this reproduces the full 108-state result to better than $10^{-4}$ $\mu_B$ at 2 and 10 K and 0.04–5 T.

**Consistency checks.** (i) *Zero exchange.* For $J_1 = J_2 = 0$, $\mathbf{D} = 0$, $D_{Ni} = 0$ and $g = 2$, Eqs. (S11) and (S12) give

$$\chi T|_{J=0} = \frac{N_A \mu_B^2}{3k_B} \sum_i g_i^2 \, S_i(S_i + 1) = 78 \, \frac{N_A \mu_B^2}{3k_B} = 9.7538 \text{ cm}^3 \text{ K mol}^{-1} \qquad (S14)$$

with the CODATA value $N_A\mu_B^2/3k_B = 0.125049$ $cm^3$ K $mol^{-1}$, reproduced by the numerical diagonalization at every temperature. (ii) *Isotropic limit.* For $\mathbf{D} = 0$, $g_{Ni} = 2$ and $D_{Ni} = 0$ the van Vleck terms vanish identically, because $\hat{m} = 2\mathbf{S}_{tot}$ commutes with $\hat{H}_0$, and Eq. (S11) reduces to Eq. (S7). Table S2 confirms agreement at the best-fit couplings. (iii) *Magnetization.* At $J = 0$, Eq. (S13) reproduces the sum of Brillouin functions for two $S = 5/2$ and one $S = 1$ to machine precision.

**Table S2.** Trimer $\chi T$ ($cm^3$ K $mol^{-1}$, trimer part only) at $J_1 = -142.72$ K, $J_2 = -71.74$ K, $g = 2$, $\mathbf{D} = 0$, computed in the two bases. The spectrum is (1, 0) at 0, (2, 1) at 1.51 K, (3, 2) at 146.5 K, (1, 1) at 285.4 K and (0, 1) at 427.4 K.

| T (K) | Coupled basis, Eq. (S7) | Product basis, Eqs. (S11)–(S12) |
| --- | --- | --- |
| 2 | 0.58408 | 0.58408 |
| 10 | 0.72072 | 0.72072 |
| 50 | 0.89046 | 0.89046 |
| 300 | 2.76588 | 2.76588 |

## S2.4 Data model and weighted nonlinear least squares

**Model.** The nominal FC $\chi T$ (Eq. 1 of the main text, $m = 3.5$ mg, $M_w = 710.7$ g $mol^{-1}$) was modeled as

$$\chi T_{nom}(T) = \frac{1}{n}\left[\chi_{trimer}T + 4.3774\, c\, \frac{T}{T-\theta} + \chi_d T\right] + \frac{M_0}{H}\,\frac{M_w}{m}\, T \qquad (S15)$$

and the nominal isotherms as

$$M_{nom}(B,T) = \frac{1}{n\,s}\left[M_{trimer}(B,T) + c\,g\,S\,\mathcal{B}_S\left(\frac{g\mu_B SB}{k_B(T-\theta)}\right) + \chi_d H\right], \qquad S = 5/2,\ g = 2 \qquad (S16)$$

in $\mu_B$ per formula unit. Here c is the number of weakly coupled $S = 5/2$ spins per $Fe_2Ni$ (Weiss constant $\theta$, mean-field treatment), $\chi_d = -1.6 \times 10^{-4}$ $cm^3$ $mol^{-1}$ is fixed (Pascal diamagnetism[6] $-3.6 \times 10^{-4}$ plus Ni(II) TIP $\approx +2 \times 10^{-4}$ $cm^3$ $mol^{-1}$), $M_0$ is a temperature-independent sample moment at 500 Oe (saturated and negligible in M(H)), n is a global normalization (true molar quantity = n × nominal) and s is the relative M(H)/M(T) scale. The default free parameters are $p = (J_1, J_2, c, \theta, M_0, n, s)$, with $g = 2$, $\mathbf{D} = 0$ and $D_{Ni} = 0$.

**Data and weights.** $\chi T$: FC branch after holder subtraction, averaged in 1 K bins between 1.5 and 20.5 K and 5 K bins above ($n_T = 96$), with

$$\sigma_i = \left[\left(\frac{M_w}{m}\,\frac{\delta M\, T_i}{H\sqrt{n_i}}\right)^2 + (0.01\,\chi T_i)^2\right]^{1/2}, \qquad \delta M = 7 \times 10^{-7}\ \text{emu} \qquad (S17)$$

M(H): all holder-subtracted readings of the 1.8, 2 and 10 K loops with $|H| \geq 200$ Oe ($n_H = 584$ readings after excluding the low-field trapped-flux region), symmetrized as $M(|B|) = \text{sgn}(H)\, M(H)$, with $\sigma = 0.005|M| + 0.002$ $\mu_B$ and weight 1/2 to account for the repeated branches.

**Objective and algorithm.**

$$\chi^2(\mathbf{p}) = \sum_i \left[\frac{\chi T_{model,i} - \chi T_i}{\sigma_i}\right]^2 + \frac{1}{4}\sum_j \left[\frac{M_{model,j} - M_j}{\sigma_j}\right]^2, \qquad \chi_\nu^2 = \frac{\chi^2}{n_T + n_H - k} \qquad (S18)$$

was minimized with `scipy.optimize.least_squares`[3] (trust-region reflective algorithm, Jacobian-based variable scaling) within bounds $-600$ K $\leq J_1, J_2 \leq 50$ K, $0 \leq c \leq 1$, $-10$ K $\leq \theta \leq 0.5$ K, $-5 \times 10^{-5} \leq M_0 \leq 8 \times 10^{-5}$ emu, $0.4 \leq n \leq 2$, $0.6 \leq s \leq 1.6$ and $0 \leq |D_{1,2}| \leq 80$ K. Each model was started from at least three points spanning $J_1 = -145$ to $-160$ K, $\rho = 0.503$–$0.51$, $c = 0.10$–$0.15$ and $n = 0.65$–$0.85$; the solution with the lowest $\chi^2$ is reported. Formal standard errors are from the Jacobian, $\mathbf{C} = (\mathbf{J}^T\mathbf{J})^{-1}\ \chi_\nu^2$. Models were compared by $\chi^2$ and $AIC = \chi^2 + 2k$.

## S3. Background Subtraction and Data Reduction

**Empty holder.** The empty holder (187.2 mg) was measured at 500 Oe on the same ZFC-warming/FC-cooling protocol as the sample (2–400 K) and in ±5 T loops at 1.8 and 2 K. Its M(T) is temperature-independent within noise (standard deviation 6–7 $\times 10^{-7}$ emu per point); a linear fit gives $M_{holder}(T) = -1.571 \times 10^{-5} + 2.85 \times 10^{-9}$ T emu, which was subtracted point by point. Relative to the corrected sample signal it amounts to ~1% at 2 K, ~33% at 300 K and ~38% at 400 K (Figure 3a of the main text shows the data before and after subtraction). The holder loops are linear and diamagnetic, with slope $-2.2 \times 10^{-8}$ emu $Oe^{-1}$ ($-1.1 \times 10^{-3}$ emu at 5 T, 1.3% of the sample moment at 2 K), plus a hysteretic offset of $\pm 1 \times 10^{-5}$ emu near zero field. The 1.8 and 2 K loops coincide within noise, so the 2 K loop was interpolated branch by branch (virgin, descending, ascending) and subtracted from the sample loops at 1.8, 2 and 10 K. Subtraction reduces the apparent zero-field offsets of the sample loops from ±10 Oe to +5.7/−8.3 Oe at 2 K and from ±15 Oe to ±1.5 Oe at 10 K. The residual offsets equal $\chi \times H_{\mathrm{off}}$ and are attributed to trapped flux in the superconducting magnet.

**Sensitivity to the holder signal.** Because the holder signal is nearly temperature-independent, a ±10% change in its scale is absorbed by $M_0$ (Table S3) and changes $J_1$ by < 1 K. $M_0$ itself is required: fixing $M_0 = 0$, i.e. using the holder subtraction and the fixed diamagnetic $\chi_d$ alone, nearly doubles the $\chi T$ part of $\chi^2$. The fitted $M_0 = 8.6 \times 10^{-6}$ emu at 500 Oe would correspond to ~0.1 μg of a ferrimagnetic iron oxide.

**ZFC and FC branches.** After holder subtraction, ZFC $\chi T$ lies up to ~25% below FC between 50 and 300 K ($\approx 1 \times 10^{-5}$ emu, largest at 100–150 K) and 6–14% above FC below 20 K (Figure 3a of the main text). The first behavior is typical of a trace superparamagnetic phase; the second, of an irreversible change of the sample during the 400 K excursion. The exact-trimer model fits the FC branch but fails on the ZFC branch ($\chi^2$ for $\chi T \approx 2400$ vs 635, with $J_1$ driven to −440 K), so only the FC branch is used.

## S4. Model Comparison, Systematics and Dzyaloshinskii–Moriya Profile

**Table S3.** Joint fits of FC $\chi T$ (96 points) and M(H) at 1.8, 2 and 10 K (584 readings). $\chi^2$ as defined in Eq. (S18); “gap” is the lowest excitation. The first row is the final fit reported in the main text; the other rows are systematic variations of the same data set.

| Model | k | $\chi^2$ ($\chi T$ / M(H)) | $J_1$ (K) | $J_2$ (K) | Gap (K) | c | n |
| --- | --- | --- | --- | --- | --- | --- | --- |
| Main fit (D = 0, g = 2) | 7 | 861 (635 / 226) | −142.7 ± 2.5 | −71.7 ± 1.3 | 1.51 | 0.108 | 0.726 |
| Holder scale × 0.9 | 7 | 863 | −143.4 | −72.1 | 1.51 | 0.108 | 0.727 |
| Holder scale × 1.1 | 7 | 860 | −142.0 | −71.4 | 1.51 | 0.107 | 0.726 |
| $M_0 = 0$ | 6 | 1289 (1160 / 129) | −112.8 | −56.8 | 1.63 | 0.086 | 0.660 |
| n = 1 fixed (s free) | 6 | 1832 (213 / 1619) | −156.6 | −78.3 | 0.28 | 0.212 | 1 |
| $g_{\mathrm{Ni}} = 2.2$ | 7 | 887 | −137.3 | −69.0 | 1.38 | 0.117 | 0.704 |
| $g_{\mathrm{Ni}} = 2.2$, $D_{\mathrm{Ni}}$ free | 8 | 888 | −135.9 | −68.3 | 1.35 | 0.118 | 0.704 |
| ZFC branch instead of FC | 6 | 2930 (2398 / 532) | −439 | −220 | 1.71 | 0.124 | 0.80 (bound) |

The free $D_{\mathrm{Ni}}$ refines to −0.8 ± 29 K and does not lower $\chi^2$; Ni(II) zero-field splitting is therefore not resolved. Fits to M(H) alone ($J_1$ fixed at −156.5 K, scale free, $M_0 = 0$) give $\Delta = 1.58$ K, $c = 0.084$ and $\chi^2 = 75.6$ ($k = 4$); adding $|D_1|$ gives $|D_1| = 0.60 \pm 0.06$ K with $\chi^2 = 72.2$ ($k = 5$, $\Delta\mathrm{AIC} = -1.4$), which is not significant and is not supported once $\chi T$ is included; adding $|D_2|$ changes nothing ($|D_2| \rightarrow 0$).

**Table S4.** Profile in $|D_1|$ (Fe–Ni DM, normal to the trimer plane) with all other parameters of the main fit refitted.

| $\lvert D_1 \rvert$ (K) | $\chi^2$ ($\chi T$ / M(H)) | $\Delta\chi^2$ | $J_1$ (K) | $J_2$ (K) | n | Lowest levels (K) |
| --- | --- | --- | --- | --- | --- | --- |
| 0 | 861.3 (635.4 / 225.9) | 0 | −142.7 | −71.7 | 0.726 | 0; 1.51 (×3) |
| 0.5 | 944.7 (699.7 / 245.0) | 83 | −142.2 | −71.4 | 0.710 | 0; 2.01 (×2); 2.90 |
| 1 | 1209.2 (883.8 / 325.4) | 348 | −142.0 | −71.0 | 0.677 | 0; 2.63 (×2); 5.33 |
| 2 | 2112.3 (1439.2 / 673.1) | 1251 | −140.1 | −68.8 | 0.624 | 0; 3.30 (×2); 11.76 |

For $|D_1| = 4$ and 8 K the fits move to different minima with $\chi^2 \geq 2075$. $\Delta\chi^2$ grows as $\approx 335\ |D_1|^2$ ($K^{-2}$), so with $\chi^2$ scaled by $\chi_\nu^2 = 1.28$ the $2\sigma$ bound ($\Delta\chi^2 = 4\chi_\nu^2$) is $|D_1| < 0.12$ K. Free fits, with or without the Fe–Fe term $|D_2|$ and from starting values 0.5–10 K, converge to $|D_1|, |D_2| \approx 0$.

Figure S3 shows why the data exclude even sub-kelvin DM exchange. Because the antisymmetric Fe–Ni term couples the (1, 0) singlet to the (2, 1) triplet at first order, it raises and splits the triplet (Figure S3a) and removes Curie weight from the lowest temperatures (Figure S3b): at fixed $J_1$ and $J_2$, the trimer $\chi T$ at 2 K falls from 0.585 to 0.548, 0.466 and 0.312 $cm^3$ K $mol^{-1}$ for $|D_1| = 0.5$, 1 and 2 K, while at 10 K it changes by less than 4%. The measured low-temperature $\chi T$ and low-field M(H) require the full Curie weight of the near-degenerate triplet, which is why $\chi^2$ rises steeply with $|D_1|$.

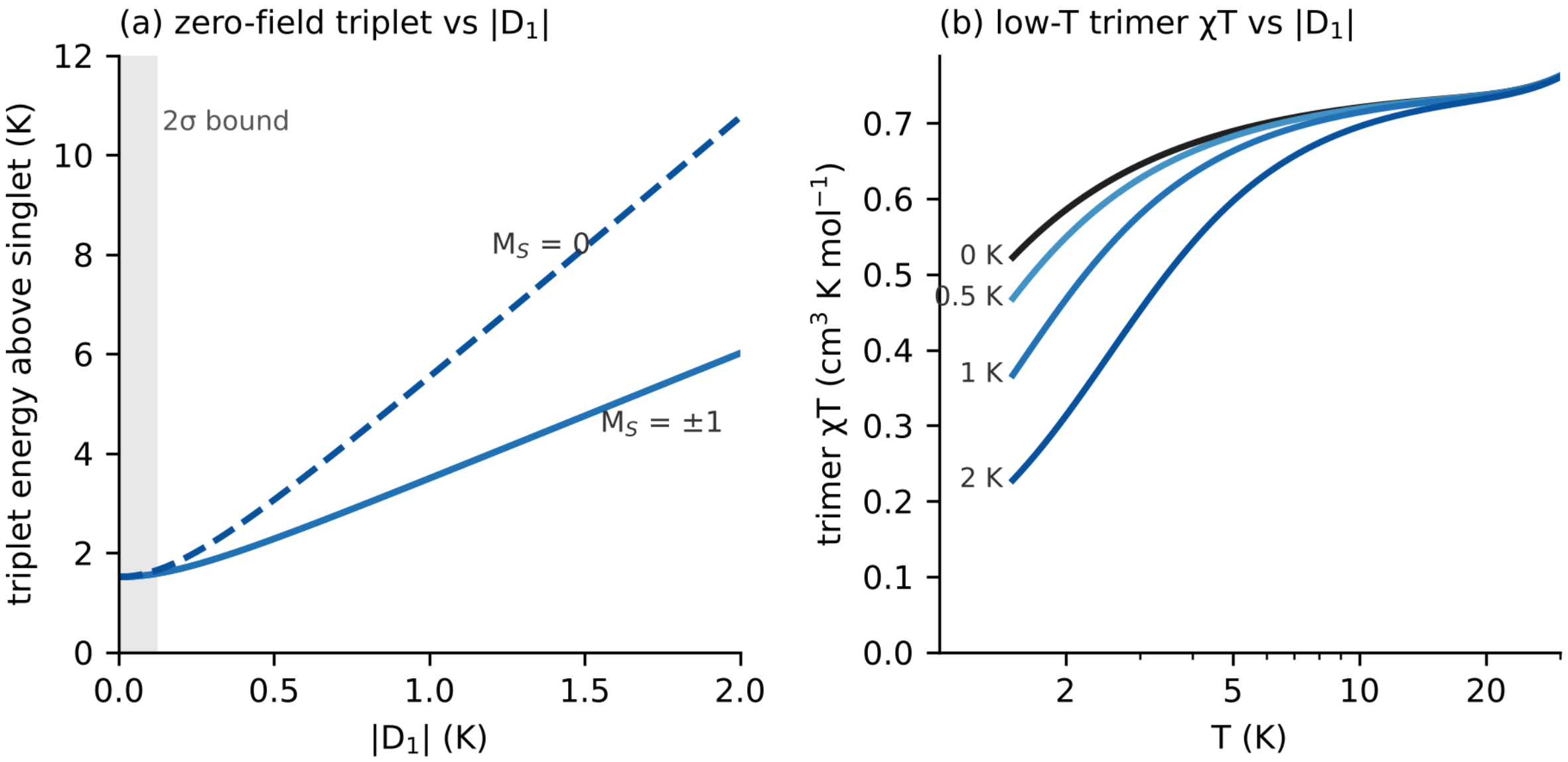

**Figure S3.** Effect of Fe–Ni Dzyaloshinskii–Moriya exchange on the fitted trimer, calculated from Eq. (S9) at the best-fit $J_1 = -142.7$ K and $J_2 = -71.7$ K ($g = 2$, $\mathbf{D}_1$ along the trimer normal). (a) Energies of the triplet components above the singlet as a function of $|D_1|$; the grey band marks the $2\sigma$ bound $|D_1| < 0.12$ K. (b) Powder-averaged trimer $\chi T$ (Kubo expression, Eq. S11) between 1.5 and 30 K for $|D_1| = 0$, 0.5, 1 and 2 K.

**Table S5.** Free-spin alternatives for the isotherms: amplitude A (spins per nominal $Fe_2Ni$) of a single Brillouin function of spin S with Weiss constant $\theta$, fitted to all three temperatures.

| S | A | $\theta$ (K) | rms ($\mu_B$) |
| --- | --- | --- | --- |
| 1/2 | 3.28 | −0.07 | 0.050 |
| 1 | 1.62 | −0.62 | 0.027 |
| 3/2 | 1.06 | −1.14 | 0.054 |
| 2 | 0.79 | −1.64 | 0.086 |
| 5/2 | 0.62 | −2.15 | 0.114 |
| Trimer model (joint fit) | — | — | 0.013 / 0.013 / 0.006 |

**Code and data availability.** The Python scripts implementing Eqs. (S1)–(S18), the holder-subtracted data, fitted curves and the full set of fit results are available from the authors.